\documentclass[prd,
 reprint,
 amsmath,amssymb,
 aps,nofootinbib,floatfix
]{revtex4-2}

\usepackage{graphicx}
\usepackage{dcolumn}
\usepackage{bm}
\newcommand{\rmi}{\mathrm{i}}
\newcommand{\rme}{\mathrm{e}}
\def\w{{\mathfrak w}}

\usepackage{amsmath,amssymb,amscd,braket,amsfonts}

\usepackage[ colorlinks=true, citecolor=blue, linkcolor=blue, urlcolor=blue ]{hyperref}

\begin{document}
\title{First-order transport coefficients from the OPE}% 
\author{Alex Ratcliffe}
\altaffiliation{a.ratcliffe@soton.ac.uk}
\affiliation{%
 Mathematical Sciences and STAG Research Centre\\
University of Southampton, Highfield, Southampton SO17 1BJ, UK
}%
\begin{abstract}
     We argue that, for a wide range of CFTs, the large imaginary-frequency expansions of retarded current and stress-tensor correlators do not receive exponentially small corrections.  This allows for the reconstruction of the correlator from thermal OPE data along the positive imaginary axis. We demonstrate how this reconstruction can be used to probe the small-frequency behaviour of the correlator. For theories that admit hydrodynamic descriptions, we show how the reconstruction can be used to estimate first-order transport coefficients from a finite amount of thermal OPE data. As an example, we reconstruct the known value of the shear viscosity from OPE data in holographic CFTs dual to AdS$_{d+1}$ black branes.
\end{abstract}
\maketitle

\section{Introduction}
 The real-time response of an operator in a quantum field theory in thermal equilibrium can be probed by the retarded Green's function 
  \begin{equation}
     G_R(t, \underline{x}) = -\rmi \theta(t)\langle\left[\mathcal{O}(t, \underline{x}),\mathcal{O}(0, \underline{0})\right]\rangle_\beta,
 \end{equation}
where $\beta =1/T$ and $T$ is the temperature. Studying this object can provide insight into many thermal phenomena such as hydrodynamic transport \cite{Kovtun:2004de}.

In thermal CFTs, the two-point function at short distances can be described by an operator product expansion (OPE), whose data consist of zero-temperature OPE coefficients and thermal one-point functions \cite{Iliesiu:2018fao}. This description can be used to obtain a short-time expansion of the retarded correlator \cite{Arnaudo:2026axe, Barrat:2026jfg} that is expected to converge. Recent works \cite{Arnaudo:2026axe, Barrat:2026jfg} have explored the connection between the short-time OPE expansion and late-time fluctuations known as quasinormal modes. The two descriptions overlap in a certain region of the complex-$t$ plane, allowing the data of one to be mapped to the other.

In this work, we ask how much of the retarded correlator can be determined solely by the thermal OPE without assuming the late-time behaviour of the correlator. In particular, we focus on conserved currents $J$ and the stress tensor $T$ at zero spatial momentum. To this end, we extend the real-time thermal OPE to spinning operators. Our main result is that, under some assumptions (a discrete spectrum, convergence of the short-time expansion, analyticity of $G_R(t,\underline{k}=0)$ for $t>0 $ with at worst exponential growth as $t\to\infty$) the thermal OPE of any CFT completely determines $\widetilde{G}_R(\omega,\underline{k}= \underline{0})$ at positive imaginary frequencies $\omega =\rmi\omega_E$, up to scheme dependence. 

More concretely, $G_R(t, \underline{k}=\underline{0})$ is the Borel transform of the asymptotic large-$\omega_E$ expansion and its Laplace transform reconstructs the momentum space correlator $\widetilde{G}_R(\rmi \omega_E, \underline{k}=\underline{0})$. This implies that the large-frequency expansion along the positive imaginary axis receives no non-perturbative exponentially suppressed corrections. This fact has previously been noted in holographic correlators \cite{Arnaudo:2026der,Grassi:2026ekz} but we present criteria for when this holds beyond holography.

 Note that at real frequency $\omega$, the retarded Green's function does receive non-perturbative contributions arising from complex-$t$ singularities of $G_R(t, \underline{k}=\underline{0})$. Such corrections have been of particular interest in holographic theories, where they are associated with null geodesics bouncing off the black hole singularity \cite{Festuccia:2005pi, Ceplak:2024bja,Afkhami-Jeddi:2025wra,Arnaudo:2026der,Jia:2026ryl,Jia:2026qvp,Grassi:2026ekz,Oh:2026qcm}.

Following the methods of \cite{Aniceto:2026zmc,Aniceto:2026vtv}, we explain how the reconstructed Green's function can be used to explore the macroscopic small-frequency regime. For theories that admit hydrodynamic descriptions \cite{Kovtun:2012rj}, we use this reconstruction to show how to estimate first-order transport coefficients from OPE data. Importantly, the reconstruction makes no assumptions regarding the macroscopic small-$\omega_E$ behaviour. 

As an explicit example of this procedure, we reconstruct the universal value of the shear viscosity $\eta$ \cite{Policastro:2001yc,Kovtun:2004de,Buchel:2004qq} from the OPE of the shear component of the stress tensor $T^{x_1 x_2}$ in holographic CFTs dual to $AdS_{d+1}$ black branes. For these systems, many terms of the large-$\omega_E$ expansion can be computed efficiently \cite{Fitzpatrick:2019zqz,Afkhami-Jeddi:2025wra} making holography an ideal laboratory to test our reconstruction.

The paper is organised as follows: In Section \ref{sec:thermal_OPE} we review some aspects of the thermal OPE, extending the description of $G_R(t, \underline{k}=\underline{0})$ from \cite{Arnaudo:2026axe,Barrat:2026jfg} to spinning operators. In Section \ref{sec:TCOPE} we present the reconstruction procedure and how it can be used to estimate transport coefficients. In Section \ref{sec:holo_example} we demonstrate the procedure for holographic CFTs. 

\section{The thermal OPE}\label{sec:thermal_OPE}
In this section, we extend the mixed time-momentum space description of the retarded correlator $G_R(t, \underline{k}=\underline{0})$ of \cite{Arnaudo:2026axe} to operators with spin.  

Consider a unitary CFT on $S^1_\beta \times \mathbb{R}^{d-1}$ that has a discrete spectrum with finite degeneracies. To derive the thermal OPEs for the $JJ$ and $TT$ correlators, we follow the argument of \cite{Iliesiu:2018fao} generalising beyond scalar operators using the results of \cite{Costa:2011mg}. 

Let $x=(\tau, \underline{x})$ and $\mathcal{\phi}^{\mu_1\dots \mu_{l_\phi}}(x)$ be an operator with spin $l_\phi$. We define the indexless operator by 
\begin{equation}
    \mathcal{\phi}(x,z) = \mathcal{\phi}^{\mu_1\dots \mu_{l_\phi}}(x)z_{\mu_1}\dots z_{\mu_{l_\phi}},
\end{equation}
where $z$ is a $d$-dimensional complex vector that squares to zero \cite{Costa:2011mg}. The OPE of two identical operators $\phi(x_1,z_1)$ and  $\phi(x_2,z_2)$ with dimension $\Delta_\phi$ and spin $l_\phi$ is given by \cite{Costa:2011mg}

\begin{equation}\label{eq:OPE}
\begin{split}
  \phi(x,z_1)\,\phi(0,z_2) \sim{}& \sum_{\mathcal{O}\in\phi\times\phi}\sum_s
  \frac{f^{(s)}_{\phi\phi\mathcal{O}}}{c_\mathcal{O}\, l_\mathcal{O}!}\,|x|^{2a_{\mathcal{O},\phi}}\\
  &\times\mathcal{O}(0,\partial_{z_3})\,t^{(s)}(x,z_1,z_2,z_3)+\dots
\end{split}
\end{equation}
 with
\begin{equation}
    a_{\mathcal{O},\phi}=\frac{\Delta_\mathcal{O}}{2}-\Delta_\phi-l_\phi -\frac{l_\mathcal{O}}2.
\end{equation}
The sum runs over all primary operators $\mathcal{O}$ that appear in $\phi \times \phi$ and $\dots$ includes all descendant operators. $t^{(s)}$ is a basis of rotationally invariant polynomials, homogeneous of degree $l_\phi$ in $z_1$ and $z_2$, of degree $l_\mathcal{O}$ in $z_3$ and of degree $2l_\phi+l_\mathcal{{O}}$ in $x$. $s$ labels the distinct polynomials $t^{(s)}$\footnote{Their precise form can be found in \cite{Costa:2011mg} equation (4.38).}. Homogeneous polynomials of this form can be expressed as
\begin{equation}
    t^{(s)}(x, z_1, z_2, z_3) = \mathcal{T}^{(s)}_{\mu_1 \dots \mu_{l_\mathcal{O}}}(x,z_1, z_2)z_3^{\mu_1}\dots z_3^{\mu_{l_\mathcal{O}}},
\end{equation}
with $\mathcal{T}_{\mu_1\dots \mu_{l_\mathcal{O}}}$ a symmetric rank $l_\mathcal{O}$ tensor. The quantity $c_\mathcal{O}$ is the coefficient appearing in the two-point function of $\mathcal{O}$ \cite{Iliesiu:2018fao}
\begin{equation}
\begin{gathered}
    \langle\mathcal{O}^{\mu_1\dots \mu_{l_\mathcal{O}}}(x)\mathcal{O}_{\nu_1\dots \nu_{l_\mathcal{O}}}(0)\rangle=c_\mathcal{O} \frac{I^{(\mu_1}_{(\nu_1}\cdots I^{\mu_{l_\mathcal{O}})}_{\nu_{l_\mathcal{O}})}-\text{traces} }{x^{2\Delta_\mathcal{O}}},\\ \quad I_\nu^\mu(x) = \delta_\nu^\mu -\frac{2 x_{\mu}x_{\nu}}{x^2}
\end{gathered}
\end{equation} 

and $f^{(s)}_{\phi \phi\mathcal{O}}$ are the three-point coefficients defined by \cite{Costa:2011mg} 

\begin{multline}
  \langle\phi(x_1,z_1)\,\phi(x_2,z_2)\,\mathcal{O}(x_3,z_3)\rangle\\
  =\sum_s f^{(s)}_{\phi\phi\mathcal{O}}\,
  \frac{t^{(s)}(\widetilde{x}_{12},\widetilde{z}_1,\widetilde{z}_2,z_3)}
  {(x_{13}x_{23})^{\Delta_\mathcal{O}+2l_\phi+l_\mathcal{O}}\;
   x_{12}^{\,2\Delta_\phi-\Delta_\mathcal{O}+2l_\phi+l_\mathcal{O}}},
\end{multline}
\begin{equation}
\begin{aligned}
     x_{ij}&=x_i-x_j, &\quad \widetilde{x}_{12} &= x_{13}{x_{23}^2}-x_{23}x_{13}^2, \\ \widetilde{z}_1 &=I(x_{13})z_1,&\quad \widetilde{z}_2 &= I(x_{23})z_2.
\end{aligned}
\end{equation}
Following the arguments of \cite{Iliesiu:2018fao}, translation invariance enforces that thermal one-point functions of descendant operators vanish. Symmetry also enforces that only operators with even spin $l_\mathcal{O}$ have non-zero thermal one-point functions. Finally, symmetry and dimensional analysis constrain the thermal one-point functions of primaries to be of the form
\begin{equation} \label{eq:one_point}
    \langle \mathcal{O}^{\mu_1 \cdots \mu_{l_\mathcal{O}}}(x)\rangle_\beta= \frac{b_\mathcal{O}}{\beta^{\Delta_\mathcal{O}}}(e^{\mu_1}\cdots e^{\mu_{l_\mathcal{O}}}-\text{traces}).
\end{equation}$b_\mathcal{O}$ is a single dimensionless constant and $e^{\mu}$ is the unit vector in the (Euclidean) time direction. Using all these facts, inserting the OPE \eqref{eq:OPE} into a thermal state yields the following expression for the thermal two-point function
\begin{multline}\label{eq:thermal_OPE1}
  \langle\phi(x,z_1)\,\phi(0,z_2)\rangle_\beta\\
  =\sum_{\mathcal{O}\in\phi\times\phi}\sum_s
  \frac{f^{(s)}_{\phi\phi\mathcal{O}}\,b_\mathcal{O}}{c_\mathcal{O}\,\beta^{\Delta_\mathcal{O}}}\,
  |x|^{2a_{\mathcal{O},\phi}}\,K^{(s)}(x,z_1,z_2).
\end{multline}
$K^{(s)}(x,z_1,z_2)$ is a polynomial, homogeneous of degree $2 l_\phi +l_\mathcal{O}$ in $x$, and homogeneous of degree $l_\phi$ in each $z_i$ given by (suppressing the index $(s)$):
\begin{equation*}
  K(x,z_1,z_2) = \big(e^{\mu_1}\cdots e^{\mu_{l_\mathcal{O}}}-\text{traces}\big)\,
  \mathcal{T}_{\mu_1\dots\mu_{l_\mathcal{O}}}(x,z_1,z_2).
\end{equation*}

The correlator $\langle\phi(x,z_1)\phi(0,z_2)\rangle_\beta$ is the Euclidean Green's function $G_E(\tau, \underline{x})$, and we obtain the following expression  
\begin{multline}\label{eq:thermalOPE2}
  G_E(\tau,\underline{x})=\sum_{\mathcal{O},s}
  \frac{f^{(s)}_{\phi\phi\mathcal{O}}\,b_\mathcal{O}}{c_\mathcal{O}\,\beta^{\Delta_\mathcal{O}}}\\
  \times\big(\tau^2+|\underline{x}|^2\big)^{a_{\mathcal{O},\phi}}\,K^{(s)}(\tau,\underline{x},z_1,z_2)
\end{multline}
where the sum is taken over all dimensions $\Delta_\mathcal{O}$ and spins $l_\mathcal{O}$ of $\mathcal{O} \in \phi \times \phi$ for which $l_\mathcal{O}$ is even. We have suppressed the dependence on $z_1$ and $z_2$ for brevity. By adapting the arguments of \cite{Arnaudo:2026axe}, the thermal OPE \eqref{eq:thermalOPE2} can be used to obtain a small-time expansion of the retarded $JJ$ and $TT$ correlator in terms of OPE data. To do this, one uses that the retarded correlator can be expressed as 
 \begin{equation} \label{eq:ret_euc}
     G_R{(t,k)} = -\rmi \theta(t) \int_{|\underline{x}|<t}d^{d-1}x\, \rme^{-\rmi\underline{k}\cdot \underline{x}} \text{disc}\, G_E(\rmi t, \underline{x}).
 \end{equation}
 By disc we mean the discontinuity defined below
 \begin{equation}
 \begin{aligned}
       \text{disc} \, G_{E}(\rmi t, \underline{x}) &= G_E(\rmi t+0^+, \underline{x})-G_E(\rmi t+0^-, \underline{x})\\
       &= 2\rmi \theta(t> |\underline{x}|) \,\text{Im}\, G_E(\rmi t+0^+,\underline{x}),
 \end{aligned}
 \end{equation}
 with second line holding for real operators. Substituting the thermal OPE expression \eqref{eq:thermalOPE2} into \eqref{eq:ret_euc} yields the following small $t$ expansion
 \begin{multline}\label{eq:retG_ints}
          G_{R}(t,0) = 2\theta(t) \sum_{\Delta_\mathcal{O}, l_\mathcal{O}} \sum_s\frac{f^{(s)}_{\phi\phi\mathcal{O}}}{c_\mathcal{O}}\frac{b_\mathcal{O}}{\beta^{\Delta_\mathcal{O}}} \sin\left(\pi  a_{\mathcal{O},\phi}\right) \\\times
    \int_{|\underline{x}|<t}d^{d-1}x\,
        (t^2-|\underline{x}|^2)^{a_{\mathcal{O},\phi}}
    K^{(s)}(\rmi t, \underline{x},z_1,z_2)
 \end{multline}
 
 Evaluating the integral (see  Appendix \ref{app:eval_int}) we obtain the following small-$t$ expansion of $G_R(t, 0)$ for operators $\phi$ valid for $0<t<t_c$ with $t_c$ the modulus of the singularity closest to the origin:
 \begin{equation} \label{eq:OPEseries}
     G_R(t, 0) = \theta(t)  t^{d-2 \Delta_\phi -1}\sum_{\Delta_\mathcal{O}}\alpha_{\Delta_\mathcal{O}}(z_1, z_2)\left(\frac{t}{\beta}\right)^{\Delta_{\mathcal{O}}},
 \end{equation}
 with coefficients given by
 \begin{equation}
  \alpha_{\Delta_\mathcal{O}}=\frac{\widetilde\alpha_{\Delta_\mathcal{O}}}{\Gamma\!\left(\frac{{\Delta_\mathcal{O}}}{2}+\frac{d+1}{2}-\Delta_\phi\right)}
\end{equation}
and
\begin{multline}
  \widetilde\alpha_{\Delta_\mathcal{O}}=-\sum_{(\Delta_\mathcal{O'},l_{\mathcal{O}'}):\Delta_\mathcal{O'}=\Delta_\mathcal{O}}\sum_s
  \frac{2\pi^{\frac{d+1}{2}}f^{(s)}_{\phi\phi\mathcal{O'}}b_{\mathcal{O}'}}{c_{\mathcal{O}'}\,\Gamma(-a_{\mathcal{O}',\phi})}\\
  \times\sum_{m=0}^{l_\phi+l_{\mathcal{O}'}/2}\frac{\left(a_{\mathcal{O}',\phi}+m+\frac{d+1}{2}\right)_{l_\phi+\frac{l_{\mathcal{O}'}}{2}-m}}{4^m\,m!}\,
  \big(\Delta^m_{\underline{y}}K^{(s)}\big)(\rmi,\underline{0}).
\end{multline}
In these formulas, the $z_i$ dependence has been suppressed and we have used the reflection formula to remove the $\sin$ factor. This is precisely the same form as presented in \cite{Arnaudo:2026axe} but with different small-$t$ coefficients. 

 \section{Reconstructing the correlator} 
\label{sec:TCOPE}
 Using the small-$t$ expansion of $G_R(t, \underline{0})$, defined in \eqref{eq:OPEseries}, we will argue that the full retarded correlator in frequency space can be reconstructed from only OPE data and a choice of renormalisation scheme along the positive imaginary frequency axis. This reconstruction requires some assumptions which we specify later in this section. We now drop the momentum dependence and write $G_R(t) = G_R(t,\underline{0})$. 

The correlator in frequency space $\widetilde{G}_R(\omega)$ is obtained by taking the Fourier transform of $G_R(t)$. This involves integrating $G_R(t)$ from $-\infty$ to $\infty$ against $\rme^{\rmi \omega t}$. Specifically, we need to integrate over the point $t=0$. Due to the $\theta(t)$ term,  the integration can only be done correctly if $G_R(t)$ is understood as a distribution (see \cite{Arnaudo:2026der} and references therein for more details). This means that although the small-$t$ expansion \eqref{eq:OPEseries} may have contributions for which $\alpha_\Delta =0$, this may only be true pointwise for $0<t<t_c$. At $t=0$ these terms may survive as delta function distributions. Practically speaking, this means we should perform the integrals first and then discard any terms that yield zero. 

With this in mind, the momentum space correlator is given by
\begin{equation}
    \widetilde{G}_R(\omega)=\int_{0^-}^{+\infty} G_R(t)\rme^{\rmi \omega t}\, dt
\end{equation}
which should be understood as a Fourier transform of a distribution. We work with imaginary frequency and set $\omega = \rmi \omega_E$:
\begin{equation}\label{eq:laplace}
    \widetilde{G}_R(\rmi\omega_E)=\int_{0^-}^{+\infty} G_R(t)\rme^{- \omega_E t}\, dt
\end{equation}
This integral has the practical advantage that any late time behaviour is exponentially suppressed. Therefore, given a finite amount of short-time thermal OPE data, any estimate of $\widetilde{G}_R(\rmi\omega_E)$ for finite $\omega_E$ will generally be more accurate than an estimate of $\widetilde{G}_R(\omega)$ with $\omega$ real and $|\omega| =|\omega_E|$.

 To compute the integral \eqref{eq:laplace}, we first note that terms in the OPE sum \eqref{eq:OPEseries} with $\Delta_\mathcal{O}+d-2\Delta_\phi\leq 0$ are non-integrable at $t=0$. Since we consider a discrete spectrum with finite degeneracies, there are finitely many $\Delta_\mathcal{O}$ that obey this bound. Therefore, we can split the retarded correlator into a regular and singular part
\begin{equation}
\begin{aligned}
  G_R^{\text{sing}}(t) &= \theta(t)\, t^{d-1-2\Delta_\phi}\!\!\sum_{\Delta\le 2\Delta_\phi-d}\!\!\alpha_{\Delta_\mathcal{O}}\left(\frac{t}{\beta}\right)^{\Delta_\mathcal{O}},\\
  G_R^{\text{reg}}(t)  &= G_R(t) -G_R^{\text{sing}}(t)
\end{aligned}
\end{equation}
with $G_R^\text{sing}$ a sum of finitely many terms. We regularise the Laplace transform of $G_R^{\text{sing}}(t)$ via analytic continuation\footnote{See \cite{Bzowski:2013sza} for a more complete discussion.}. Setting $p = d-1-2\Delta_\phi+\Delta_\mathcal{O}$ the Laplace transform of a single term in $\widetilde{G}_R^\text{sing}$ is given by
\begin{equation}\label{eq:anCon}
\begin{aligned}
     \int_{0^-}^{+\infty} dt\, \alpha_{\Delta_\mathcal{O}} t^p e^{-\omega_E t} &= \widetilde{\alpha}_{\Delta_\mathcal{O}}\frac{\Gamma(p+1)}{\Gamma(\frac{p}{2}+1)}\omega_E^{-p-1}\\
     &= \widetilde{\alpha}_{\Delta_\mathcal{O}}\frac{2^p}{\sqrt{\pi}}\Gamma\left(\frac{p+1}{2}\right)\omega_E^{-p-1}.
\end{aligned}
\end{equation}
Then provided $-p-1\notin 2\mathbb{Z}_{\ge0}$ the right hand side defines the Laplace transform for powers of $p$ where the integral would not usually converge. Note that if $-p$ were a positive even integer and we set $\alpha_{\Delta_\mathcal{O}}$ to zero before performing the integral, then we would have missed its contribution to the frequency space correlator.

If $p=-2m-1$ with $m\in \mathbb{Z}_{\geq0}$ then $\Gamma(p+1)$ has a pole. To account for this, we let $p =-2m-1+\epsilon$ and expand for small $\epsilon$. The analytic continuation is then given by
\begin{multline}
  \int_{0^{-}}^{+\infty} dt\,\alpha_{\Delta_\mathcal{O}}\,t^p\,\rme^{-\omega_E t}
  =\widetilde{\alpha}_{\Delta_\mathcal{O}}\,\frac{(-1)^m\,\omega_E^{2m}}{4^m\sqrt{\pi}\,m!}\\
  \times\left(\frac{1}{\epsilon}+\frac12\psi(m+1)+\log 2-\log\frac{\omega_E}{\mu_m}+\mathcal{O}(\epsilon)\right).
\end{multline}
where $\mu_m$ is scheme dependent. If $\widetilde\alpha_\Delta \neq 0$, then the pole can be removed by a local counterterm. Taking the minimal subtraction, we have 
\begin{multline}
  \int_{0^{-}}^{+\infty} dt\,\alpha_\Delta\,t^p\,\rme^{-\omega_E t}
  =\widetilde{\alpha}_\Delta\,\frac{(-1)^m\,\omega_E^{2m}}{4^m\sqrt{\pi}\,m!}\\
  \times\left(\frac12\psi(m+1)+\log 2-\log\frac{\omega_E}{\mu_m}\right).
\end{multline}
 If, instead, $\widetilde{\alpha}_{\Delta_\mathcal{O}} = 0$ for this value of $p$ then $\widetilde{\alpha}_{\Delta_\mathcal{O}}=\mathcal{O}(\epsilon)$ cancels the poles and we are left with a contact term
 \begin{equation}
    \int_{0^{-}}^{+\infty} dt\,\alpha_{\Delta_\mathcal{O}} t^p\,\rme^{-\omega_E t}
  =\kappa_m \omega_E^{2m}.
\end{equation}
The value of $\kappa_m$ is scheme dependent and depends on how the limit is taken.
 
 Combining these definitions, the retarded correlator along the positive imaginary axis is given exactly by  
\begin{multline}\label{eq:GR_freq}
    \widetilde{G}_R(\rmi \omega_E)=\\
  \!\!\sum_{\Delta_\mathcal{O}\le 2\Delta_\phi-d}\!\!\beta^{-\Delta_\mathcal{O}}\,\mathcal M_{\Delta_\mathcal{O}}(\omega_E)
  +\int_0^{+\infty} \rme^{-\omega_E t}G_R^{\text{reg}}(t)\,dt,
\end{multline}
with $n\equiv 2\Delta_\phi-d-\Delta_\mathcal{O}$ and
\begin{multline}\label{eq:curlyM}
     \mathcal{M}_\Delta(\omega_E)=\\
  \begin{cases}
    \widetilde{\alpha}_\Delta\,\frac{2^{-n-1}}{\sqrt{\pi}}\,\Gamma\!\left(-\frac{n}{2}\right)\omega_E^{n}, & n\notin2\mathbb Z_{\ge0},\\[6pt]
    -\widetilde{\alpha}_\Delta\,\frac{(-1)^m}{4^m\sqrt{\pi}\,m!}\,\omega_E^{2m}\log\frac{\omega_E}{\mu_m}, & n=2m,\ \widetilde{\alpha}_\Delta\neq0,\\[6pt]
    \kappa_m\,\omega_E^{2m}, & n=2m,\ \widetilde{\alpha}_\Delta=0,
  \end{cases}
\end{multline}
where we have absorbed the constant terms in the second case into $\mu_m$.

Then provided that there exist real numbers $K>0$ and $M$ such that
\begin{equation}\label{eq:exp_growth}
    |G_R(t,0)| \leq K \rme ^{Mt}
\end{equation}
as $t \to \infty$, the integral of $G_R^\text{reg}(t)$ converges for $\omega_E>M$. 

The OPE describes $G_R(t,\underline{0})$ for $0<t<t_c$ but evaluating the integral in \eqref{eq:GR_freq} requires $G_R(t,\underline{0})$ for all $t>0$. If $G_R(t,\underline{0})$ is analytic on $(0,\infty)$ then $G_R(t,\underline{0})$ is the unique analytic continuation of the OPE series \eqref{eq:OPEseries} and the OPE data fully specifies $\widetilde{G}_R(\rmi\omega_E,0)$ up to the scheme dependent terms $\mu_m$, $\kappa_m$. Note that the analyticity of $G_R(t,0)$ is not guaranteed; for example, there are examples of CFTs in a finite volume where this is false. 

The analyticity of $G_R(t)$ combined with the expression \eqref{eq:GR_freq} constrains the form of the large-$\omega_E$ expansion of $\widetilde{G}_R(\rmi\omega_E)$. The expression \eqref{eq:GR_freq} can be understood as a resummation of the asymptotic large-$\omega_E$ expansion of $\widetilde{G}_R(\rmi\omega_E)$. To resum the large-$\omega_E$ expansion, one first calculates the Borel transform defined by the term-by-term operation
\begin{equation} \label{eq:Borel_transform}
   \mathcal{B}: \,  \omega_E^{-a} \to \frac{t^{a-1}}{\Gamma(a)}.
\end{equation}
The resummed function is then obtained by analytically continuing the Borel transform and taking the Laplace transform of this continuation. If the analytically continued Borel transform contains singularities along the integration path defining the Laplace transform, then the large-$\omega_E$ expansion may receive non-perturbative corrections \cite{Aniceto:2018bis}. 

The OPE expansion \eqref{eq:OPEseries} of $G_R(t)$ is the Borel transform of the large-$\omega_E$ expansion of $\widetilde{G}_R(\rmi\omega_E)$. The assumption that $G_R(t)$ is analytic on $(0,\infty)$ means there are no singularities along the direction of integration, thus no possible source of non-perturbative contributions to the large-$\omega_E$ expansion of $\widetilde{G}_R(\omega_E)$. This means that Borel resummation of the perturbative large-$\omega_E$ expansion reconstructs $\widetilde{G}_R(\rmi\omega_E)$ and this is controlled by OPE data plus scheme choice. However, for general arguments of $\omega$ there may be non-perturbative contributions. For example, when analytically continuing to real $\omega$ the integration path in the Laplace transform has to be deformed and the large-$\omega$ expansion acquires non-perturbative corrections as a result. The form of these corrections is dictated by the large-$\Delta$ behaviour of $\alpha_\Delta$ \cite{Aniceto:2018bis}. This can be seen explicitly in holographic theories \cite{Afkhami-Jeddi:2025wra,Grassi:2026ekz}.

 \subsection{Approximating the correlator}
The lack of non-perturbative terms in the large-$\omega_E$ expansion has the computational advantage that only perturbative data is required to reconstruct the correlator. We now discuss how the formula \eqref{eq:GR_freq} for $\widetilde{G}_R(\rmi\omega_E)$ in combination with a finite amount of OPE data can probe the small $\omega_E$ behaviour of $\widetilde{G}_R(\rmi\omega_E)$.

The thermal OPE provides the small-$t$ expansion for $G_R(t)$
\begin{equation}
  G_R^\text{reg}(t)=  \sum_{\Delta_\mathcal{O}>2\Delta_\phi -d} t^{d-2\Delta_\phi-1}\alpha_{\Delta_\mathcal{O}}\left(\frac{t}{\beta}\right)^{\Delta_\mathcal{O}}, \quad 0<t<t_c.
\end{equation}
To evaluate $\widetilde{G}_R(\omega_E)$, we need to integrate $G_R^\text{reg}(t)$ from $0$ to infinity. This requires an analytic continuation of $G_R^\text{reg}(t)$. With finite OPE data, we can only do this approximately. One can use any approximation scheme, but we use a Pad\'e approximant for the sake of clarity.

The approximation to the retarded correlator is then 
    \begin{multline}\label{eq:GR_freq_approx}
\widetilde{G}_R(\rmi\omega_E)\approx
  \!\!\sum_{\Delta\le 2\Delta_\phi-d}\!\!\beta^{-\Delta}\,\mathcal M_\Delta(\omega_E)
  \\+\int_0^{+\infty} \rme^{-\omega_E t} P_{L,M}\left[G^{\text{reg}}_R\right](t)\,dt,
    \end{multline}
where $P_{L,M}$ denotes an order $(L,M)$ approximant. The values of $L$ and $M$ are a choice that one has to make.

As written, the integral on the right hand side of equation \eqref{eq:GR_freq_approx} may or may not be convergent for all $\omega_E\geq 0$. Furthermore, the accuracy of the integral decreases as $\omega_E$ becomes smaller. To avoid these issues, we use the approximate form \eqref{eq:GR_freq_approx} to construct a Taylor series around a finite positive imaginary point $\omega_0$ where the integral converges 
\begin{equation}
    \widetilde{G}_R(\rmi\omega_E;\omega_0)=\sum_{m=0}^M \frac{(\omega_E-\omega_0)^m}{m!} \left.\frac{d^m}{dx^m}\widetilde{G}^{(m)}_R(\rmi x)\right|_{x=\omega_0}.
\end{equation}
We can always construct a Taylor series of this form because $\widetilde{G}_R(\omega)$ is analytic in the upper half plane. Finally, we take an order $(\lfloor M/2\rfloor-1,\lfloor M/2\rfloor-1)$ Pad\'e approximant of this Taylor series to improve the accuracy $\widetilde{G}_R(\rmi\omega_E;\omega_0)$ away from $\omega_0$. This provides an approximation to $\widetilde{G}_R(\omega)$ valid for small $\omega_E$ built only from thermal OPE data and scheme choice. We emphasise that this calculation assumes nothing about the small-frequency nature of the theory beyond the exponential bound \eqref{eq:exp_growth} of $G_R(t)$.

\subsection{Hydrodynamics and transport coefficients}
When a theory admits a hydrodynamic description, the reconstruction can be used to estimate the first-order hydrodynamic transport coefficients from a finite amount of thermal OPE data as we now explain.

Hydrodynamics is an effective description of a QFT at large distances and late times, i.e. for small $\omega$ and $|\underline{k}|$. For conformal field theories in the Landau frame, there is one first-order transport coefficient for the stress tensor $T^{\mu\nu}$ and one for the current $J^\mu$ - the shear viscosity $\eta$ and conductivity $\sigma$ respectively \cite{Kovtun:2012rj}.

 Using linear response theory in conjunction with the assumptions of hydrodynamics, the transport coefficients can be extracted from retarded correlators via the Kubo-Green relations
\begin{equation}
\begin{aligned}
    \eta &=-\lim_{\omega\to 0} \frac{1}{\omega}\text{Im}\, G^{T^{x_1 x_2}T^{x_1 x_2}}_R(\omega, \underline{0})\\
    \sigma &=-\lim_{\omega\to 0} \frac{1}{\omega}\text{Im}\, G^{J^{x_1}J^{x_1}}_R(\omega, \underline{0})\\
\end{aligned}
\end{equation}
Equivalently, this states that
\begin{equation*}
    G^{T^{x_1 x_2}T^{x_1 x_2}}_R(\omega,\underline{0})= G^{T^{x_1 x_2} T^{x_1 x_2}}_R(0,\underline{0}) -\rmi \eta \omega+\dots
\end{equation*}
Similarly, the conductivity appears in the retarded Green's function of the current-current correlator as
\begin{equation}
    G_R^{J^{x_1}J^{x_1}}(\omega, \underline{0}) =G_R^{J^{x_1}J^{x_1}}(0, \underline{0})  -\rmi \sigma \omega + \dots
\end{equation}
However, we do not need to restrict ourselves to $\omega$ real and positive. We can set $\omega = \rmi \omega_E$:
\begin{equation*}\label{eq:hydroexpansion}
\begin{aligned}
       G^{T^{x_1 x_2} T^{x_1 x_2}}_R( \rmi\omega_E, \underline{0})&= G^{T^{x_1 x_2} T^{x_1 x_2}}_R(0,\underline{0})+ \eta \omega_E +\dots\\
         G_R^{J^{x_1}J^{x_1}}( \rmi\omega_E, \underline{0}) &= G_R^{J^{x_1}J^{x_1}}(0, \underline{0})+ \sigma \omega_E + \dots 
\end{aligned}
\end{equation*}
and the transport coefficients can be extracted by evaluating\footnote{This fact is often used to estimate transport coefficients from lattice simulations where Euclidean data can be computed \cite{Meyer:2011gj}.}
\begin{equation}\label{eq:TCformula}
\begin{aligned}
      \eta &=\lim_{\omega_E\to 0} \frac{d}{d \omega_E}G_R^{T^{x_1 x_2}T^{x_1 x_2}}(\rmi \omega_E, 0),\\
       \sigma &=\lim_{\omega_E\to 0} \frac{d}{d \omega_E}G_R^{J^{x_1}J^{x_1}}( \rmi\omega_E, 0).
\end{aligned}
\end{equation}
Using these formulas, we can obtain estimates for $\eta$ and $\sigma$ by approximating the value of the derivative of $\widetilde{G}_R(\omega,\underline{0})$ using the method described in the previous subsection. The retarded correlators for the components $T^{x_1x_2}$ and $J^{x_1}$ can be extracted from the expression \eqref{eq:GR_freq} by taking appropriate values of $z_i$ and then specific linear combinations of the retarded correlators.
\section{A Holographic Example}\label{sec:holo_example}
To demonstrate the reconstruction procedure, we now compute the shear viscosity $\eta$ in strongly coupled holographic CFTs using only the thermal OPE expansion of the shear stress correlator:
\begin{equation}\label{eq:retcolholo}
    G_R(t,\underline{0}) =-\rmi \theta(t)\int_{|\underline{x}|<t}d^{d-1}x\,\langle [T^{x_1x_2}(t,\underline{x})T^{x_1x_2}(0,\underline{0})]\rangle_\beta.
\end{equation}
Holography allows us to compute the shear viscosity $\eta$ and  thermal OPE data exactly, allowing for a precise comparison between the actual and reconstructed value.

The holographic CFTs we consider are dual to the AdS$_{d+1}$ black branes with metric in static coordinates given by 
\begin{equation}
    ds^2 =-r^2f(r) dt^2 +\frac{1}{r^2f(r)}dr^2 +r^2 dx_i^2
\end{equation}
with $i=1,\dots, d-1$ and \begin{equation}
f(r) = 1-\left(\frac{r_h}{r}\right)^{d}.
\end{equation}
 The AdS radius is set to 1 and $r_h = 4\pi /(d\beta )$ is the horizon radius with $\beta = 1/T$ the inverse Hawking temperature.

The retarded correlator \eqref{eq:retcolholo} can be obtained by considering linearised metric perturbations of the form $h^{x_1}_{x_2}= \phi(r)\rme^{-\rmi \omega t + \rmi kx_{d-1}}$. The radial component $\phi(r)$ obeys the same equation as a massless minimally coupled scalar in AdS$_{d+1}$ \cite{Son:2002sd,Kovtun:2005ev}
\begin{equation}\label{eq:scalar_eqn}
   \phi''(r) +\left(\frac{f'}{f}+\frac{d+1}{r}\right)\phi'(r) +\frac{\omega^2/f -k^2}{r^4 f}\phi(r) = 0.
\end{equation}
  We introduce the dimensionless coordinate 
\begin{equation}
    u = r_h/r
\end{equation}
and the equation is now given by
\begin{equation}\label{eq:scalar_eqn_u}
    Z''(u) +\left[\frac{f'(u)}{f(u)} -\frac{d-1}{u}\right]Z'(u) +\left[\frac{\w^2 }{f(u)^2}\right] Z(u) = 0
\end{equation}
now with $f(u) = 1-u^{d}$, $\w = \omega/r_h$ and we have set $k =0$. The prescription for obtaining the retarded correlator is then as follows: let $Z_{\text{in}}(u)$ denote the infalling solution to \eqref{eq:scalar_eqn_u} near the horizon $u =1$. Close to the horizon, it behaves as 
\begin{equation}
    Z_{\text{in}}(u) =(1- u)^{-\rmi \w/d}[1+\mathcal{O}(1-u)]
\end{equation}
Close to the boundary of AdS$_{d+1}$, this solution behaves as
\begin{multline}
       Z_{\text{in}}(u) \sim \mathcal{A}(\w)\left[1+\dots +a_{\log}u^{d}\log(u/u_0)+ \dots\right]\\ +\mathcal{B}(\w)u^{d}+\dots
\end{multline}
 where $a_{\log} =0$ for $d$ odd and $u_0=r_h/\mu$ with $\mu$ a fixed renormalisation scale. Changing $\mu$ shifts the coefficient of $\w^{d}$ which is equivalent to changing a scheme-dependent contact term \cite{deHaro:2000vlm}. The retarded Green's function is then given by \cite{Son:2002sd,Kovtun:2005ev}  
\begin{equation}\label{eq:greens_func_holo}
      \widetilde{G}_{\text{R}}(\w) \propto\left[\frac{\mathcal{B}(\w)}{\mathcal{A}(\w)} + \text{contact terms}\right]
\end{equation}
up to some normalisation factor that is irrelevant for demonstrating the procedure. We now want to use this prescription to calculate the large frequency expansion of \eqref{eq:greens_func_holo}. 

The large frequency limit of holographic retarded correlators has been extensively studied. In \cite{Afkhami-Jeddi:2025wra} it was shown that for scalar operators in even dimensions, the large real $\w$ of $\eqref{eq:greens_func_holo}$ receives non-perturbative corrections controlled by complex-time singularities of $G_R(t, \underline{0})$ associated with null geodesics that bounce off the black hole singularity. Similarly, in \cite{Grassi:2026ekz} it was shown that for scalar operators with $\Delta-d/2\notin \mathbb{Z}$ and even $d$\footnote{The stress tensor has $\Delta=d$ and so the case we are considering is excluded from the analysis of \cite{Grassi:2026ekz}.} there exists a wedge centred on the positive imaginary axis where the retarded Green's function can be completely reconstructed from its perturbative large frequency data - i.e. thermal OPE data.  From the perspective of Section \ref{sec:TCOPE}, this follows provided $G_R(t,\underline{k}=\underline{0})$ is analytic for $t\in(0,\infty)$.

We obtain many terms in the large-$\w$ expansion of $\widetilde{G}_R(\w)$ by adapting the arguments of \cite{Afkhami-Jeddi:2025wra} to our case. The details are discussed in Appendix \ref{app:WKB_analysis}. From this procedure, one finds that the expansion of $\widetilde{G}_R(\w)$ for large positive imaginary $\w=\rmi \w_E$ is given by (ignoring the prefactor)
\begin{equation}\label{eq:holo_GF}
   \widetilde{G}_R( \rmi\w_E) \sim\w_E^{d}\left[g_{-1}+
   g_l\log\left(\w_E u_0\right)\right]+ \sum_{n=0}^\infty g_n\w_E^{-{dn}}
\end{equation}
where $g_l$ is 0 for $d$ odd. The coefficients $g_n$ are related to the thermal OPE data by the formulas \eqref{eq:curlyM} and \eqref{eq:anCon}. Importantly, this expansion contains no non-perturbative contributions as expected from the arguments of Section \ref{sec:TCOPE}. 
\subsection{Reconstructing the shear viscosity}
We now use the expansion \eqref{eq:holo_GF} of $\widetilde{G}_R(\rmi\w_E)$ to reconstruct the shear viscosity $\eta$ by applying the algorithm proposed in Section \ref{sec:TCOPE}. Firstly, we note that the derivative of 
\begin{equation}\label{eq:holo_sing_piece}
    \widetilde{G}_R^{\text{sing}}(\rmi\w_E) =  \w_E^{d}[g_{-1}+g_l\log(u_0 \w_E )]+g_0
\end{equation}
vanishes at $\w_E=0$ so the exact result is independent of scheme choice. We subtract the singular piece  $\widetilde{G}_R^{\text{sing}}(\rmi\w_E) $ from the expansion \eqref{eq:holo_GF} and then take the Borel transform of the remaining terms to obtain
\begin{equation}
G^\text{reg}_R(t)=\sum_{n=1}^{N} \frac{g_n}{\Gamma(dn)}t^{{dn}-1}
\end{equation}
where $\mathcal{B}$ denotes the Borel transform defined in equation \eqref{eq:Borel_transform} and $N$ denotes the number of terms kept in the large-$\w_E$ expansion. Now that we have $G_R^\text{reg}(t)$ we apply the algorithm of Section \ref{sec:TCOPE} to estimate
\begin{equation}
    \hat{\eta} = \left.\frac{d}{d\w_E} \widetilde{G}_R(\rmi \w_E)\right|_{\w_E=0}.
\end{equation}
where the hat denotes that this is the shear viscosity divided by the normalisation constant that we are omitting. Note that although in this case the result is theoretically independent of $\widetilde{G}_R^\text{sing}(\rmi\w_E)$, including this piece when calculating the derivatives at a finite point $\w_0$ drastically improves the estimate of $\hat{\eta}$. This is because the hydrodynamic assumptions enforce that the full correlator $\widetilde{G}_R(\rmi\w_E)$ contains no logarithmic behaviour for small $\w_E$, meaning that $\widetilde{G}_R(\rmi\w_E) -\widetilde{G}^\text{sing}_R(\rmi\w_E)$ does. Therefore,  the second Pad\'e approximant built from the Taylor series at a finite point must capture this behaviour which reduces the stability of the approximant. Thus, we calculate the derivatives with $\widetilde{G}^\text{sing}_R(\rmi\w_E)$ included.
\begin{table}[]
    \centering
    \begin{tabular}{|c|c|}\hline
         Dimension $d$& Relative error VS known result $(\%)$ \\ \hline
        3 &$6.780\times10^{-8}$ \\ \hline
         4&$0.00006398$\\ \hline
         5 &$0.0002260$\\ \hline
         6&$0.1472$\\ \hline
         7&$3.672$\\ \hline
    \end{tabular}
    \caption{The relative error between the estimated shear viscosity and the exact result $\hat{\eta} = -1/{d}$. We take $N=100$ and use an $(L,M)= (49,49)$ Pad\'e approximant with variable $t^{d}$ to analytically continue $G_R^{\text{reg}}(t)$. We then take the median result of the estimates obtained with $\w_0 \in\{6,8,10,12\}$ and $28,30,32$-terms in the Taylor expansion around $\w_0$.}
    \label{tab:results}
\end{table}

 Accounting for our conventions, the exact value of $\hat{\eta}$ is 
 \begin{equation}
    \hat{\eta} = - \frac{1}{d}.
 \end{equation}
 The comparison of the reconstructed value to this value for $d=3,\dots,7$ and $N=100$ is shown in Table \ref{tab:results}. To obtain accurate results, we vary the point $\w_0$  at which the Taylor series is constructed and the number of terms in this Taylor series. This gives us many predictions for $\hat{\eta}$. This set of values has high variance as the method can vary wildly when there are spurious poles in the Pad\'e approximants of the Borel transforms. We could remove such entries from the set, but we find that taking the median gives good predictions.
 
 As $d$ increases, the accuracy of the estimate deteriorates. This is because the Borel plane singularities become closer to the integration axis as $d$ increases. This decreases the accuracy of the Borel transform Pad\'e approximants. We expect that this issue can be resolved by using conformal maps \cite{Costin:2021bay}. These maps simplify the singularity structure of the Borel plane and greatly increase the accuracy of the Pad\'e approximants. The drawback of this method is that it requires knowledge of the Borel-plane singularities. However, given enough terms of the large-$\w$ expansion one can estimate the location of such singularities using the large-order relations \cite{Aniceto:2018bis}. We hope to explore this methodology in future work.
\section{Discussion}
The thermal OPE is an infinite series that captures much more than just short distance physics. We have demonstrated how to directly extract detailed information about long distance physics without prior assumptions about the behaviour in this regime.

We have argued that, for a large class of CFTs, the current and stress tensor frequency space retarded correlators at zero spatial momentum and along the positive imaginary axis are completely determined by OPE data up to scheme dependent terms. This implies that the large positive imaginary frequency expansion contains no non-perturbative terms.  We then showed how this reconstruction can be used to probe the small-frequency behaviour of the correlator. Importantly, the reconstruction does not make any assumptions regarding the structure of $\widetilde G_R(\w)$ at small-frequency.

If the theory does admit a hydrodynamic description, we demonstrated how the reconstruction can be used to compute first-order transport coefficients. As an example of the procedure, we reconstructed the known value of the shear viscosity in holographic CFTs dual to $AdS_{d+1}$ black branes. 

Given  sufficient thermal OPE data, this method provides a potentially viable way to compute first-order transport coefficients in CFTs. However, for many theories of interest, only a limited amount of thermal OPE data is available, often to a few digits of accuracy \cite{Iliesiu:2018fao,Barrat:2025wbi,Barrat:2026jfg,Barrat:2026kea} and the method is not feasible. It would be interesting to explore how few terms in the large-frequency expansion are needed to obtain sensible estimates. Furthermore, whether combining the resummation with lattice method or an ansatz for the small-frequency behaviour can be used to make useful predictions \cite{Caron-Huot:2009ypo,Katz:2014rla}. An approach along these lines was adopted in \cite{Barrat:2026kea} resulting in improved estimates of macroscopic quantities.

As long as $G_R(t)$ is analytic along $t\in (0,\infty)$ the reconstruction is agnostic to the other singularities present in the complex-$t$ plane. This has two consequences. First, a large amount of thermal OPE data is required for accurate reconstruction. This is essentially because the large orders of the small-$t$ expansion contain information regarding the singularities. In the frequency domain this is the statement of the large order relations of resurgence \cite{Aniceto:2018bis}. If the large-$\Delta_\mathcal{O}$ behaviour of the coefficients $\alpha_{\Delta_\mathcal{O}}$ is known, then the complex-$t$ singularities can be encoded in the method via conformal maps, greatly reducing the number of large-$\w_E$ terms required for accurate reconstruction.

Second, one has to analytically continue $G_R(t)$ along the real-$t$ axis (which can be done using Pad\'e approximants). This obfuscates the relationship between the thermal OPE data and the small-$\w_E$ behaviour. If one had sufficient information regarding the singularities, a hyperasymptotic approximation \cite{10.1098/rspa.1990.0111} could instead be used and one could attempt to make the analytic dependence explicit.

The current formulation of the method will fail if there are singularities lying along $t\in (0,\infty)$. It would be interesting to explore such cases and to see if the correlator can still be reconstructed. The integration path of the Laplace transform would need to be deformed to avoid the singularities which would then lead to non-perturbative corrections. These non-perturbative corrections are ambiguous, depending on whether the contour is deformed to the right or left of the singularities. We expect that this could be resolved by a median resummation procedure \cite{Aniceto:2013fka} and that the full correlator could be recovered despite this.

\begin{acknowledgments}
I would like to thank In\^es Aniceto, Paolo Arnaudo, Pavel Kovtun, James Ratcliffe and Michał Spaliński for vital comments, discussions and support. I acknowledge the use of AI in assisting with calculations and proofreading of the manuscript. I am supported by UKRI STFC consolidated grant ST/X000583/1, “New Frontiers in Particle Physics, Cosmology and Gravity”.
\end{acknowledgments}

\bibliography{hydro-biblio}

\appendix
\section{Evaluating the integrals} \label{app:eval_int}
In this appendix, we outline how to calculate the integrals
\begin{equation}
       \int_{|\underline{x}|<t}d^{d-1}x\,
        (t^2-|\underline{x}|^2)^{a_{\mathcal{O},\phi}}
    K^{(s)}(\rmi t, \underline{x},z_1,z_2)
\end{equation}
defining the correlator in equation \eqref{eq:retG_ints}.
 Since $K^{(s)}$ is homogeneous of degree $2l_\phi+l_\mathcal{O}$ in ($\tau, \underline{x}$), we can set $\underline{y}= \underline{x}/t$ to obtain
 \begin{multline}
         \int_{|\underline{x}|<t}d^{d-1}x\,
        (t^2-|\underline{x}|^2)^{a_{\mathcal{O},\phi}}
    K^{(s)}(\rmi t, \underline{x},z_1,z_2)=\\t^{\Delta_\mathcal{O}-2\Delta_\phi+d-1}\mathcal{I}^{(s)}(z_1,z_2)
 \end{multline}

 where \begin{multline}
          \mathcal{I}^{(s)}(z_1,z_2)= \\\int_{|\underline{y}|<1}d^{d-1}y\,
        (1-|\underline{y}|^2)^{a_{\mathcal{O},\phi}}
    K^{(s)}(\rmi, \underline{y},z_1,z_2).
 \end{multline}
 
From this point on, we suppress the dependence on $z_i$. To evaluate the integral $\mathcal{I}^{(s)}$, we first write $K^{(s)}$ as a sum of homogeneous pieces of degree $k$ in $\underline{y}$
\begin{equation}
    K^{(s)}(\rmi, \underline{y}) = \sum_{k=0}^{2l_\phi+l_\mathcal{O}}Q_k(\underline{y}).
\end{equation}
 The integrals of the terms with odd $k$ vanish and we are left with 
 \begin{equation}
 \begin{aligned}
       \mathcal{I}^{(s)}&=\sum_{m=0}^{l_\phi +l_\mathcal{O}/2} \int_{|\underline{y}|<1}d^{d-1}y\,
        (1-|\underline{y}|^2)^{a_{\mathcal{O},\phi}}Q_{2m}.
 \end{aligned}
 \end{equation}
Note that $l_\mathcal{O}/2$ is an integer since only terms with even spin appear in the thermal OPE. The individual integrals of $Q_{2m}$ can be computed by setting $\underline{y}=r \hat{y}$:

\begin{equation*}
\begin{split}
  &\int_{|\underline{y}|<1}d^{d-1}y\,(1-|\underline{y}|^2)^{a}\,Q_{2m}(\underline{y})\\
  &\quad=\int_0^1 dr\,r^{d-2+2m}(1-r^2)^{a_{\mathcal{O},\phi}}\int_{S^{d-2}}d\Omega\,Q_{2m}(\hat{y})\\
  &\quad=\frac{\Gamma\!\left(m+\frac{d-1}{2}\right)\Gamma(a_{\mathcal{O},\phi}+1)}{2\,\Gamma\!\left(a_{\mathcal{O},\phi}+m+\frac{d+1}{2}\right)}
  \int_{S^{d-2}}d\Omega\,Q_{2m}(\hat{y}).
\end{split}
\end{equation*}

For a homogeneous function of degree $k$ we have $\underline{y}\cdot\nabla Q_k=k Q_k$, meaning that 
\begin{equation}
    \int_{S^{d-2}}d\Omega \, Q_k = \frac{1}{k}\int_{S^{d-2}}d\Omega\, \hat y \cdot \nabla Q_k.
\end{equation}
Then, by using the divergence theorem this integral can be written as
\begin{equation}
    \int_{S^{d-2}} d\Omega\, \hat{y} \cdot \nabla Q_k =\int_B d^{d-1}y\, \Delta Q_k
\end{equation}
where $\Delta=\Delta_{\underline{y}}$ is the $d-1$ dimensional spatial Laplacian.
 $\Delta Q_k$ is homogeneous of degree $k-2$ so we can write 
 \begin{equation}
      \int_B d^{d-1}y\,  \Delta Q_k = \int_0^1dr \, r^{d-2+k-2}\int_{S^{d-2}}d\Omega\, \Delta Q_k
 \end{equation}
 which yields a recursive formula that can be used to evaluate the integral
 \begin{equation}
     \int_{S^{d-2}} d\Omega\,  Q_k = \frac{1}{k(d+k-3)}\int_{S^{d-2}}d\Omega\,\Delta Q_k .\,
 \end{equation}
 For degree $k=2m$ this recursion is applied $m$ times until the constant value $\Delta^m Q_{2m}$ is reached and the recursion stops. This gives 
 \begin{equation}
       \int_{S^{d-2}} d\Omega\,  Q_{2m}  =\frac{2\pi ^{(d-1)/2}}{\Gamma\left(m+\frac{d-1}{2}\right)}\frac{\Delta^m Q_{2m}(0)}{4^mm!}
 \end{equation}
 therefore the whole integral is given by 
\begin{multline}
          \int_{|\underline{y}|<1}d^{d-1}y\,
        (1-|\underline{y}|^2)^{a_{\mathcal{O},\phi}}Q_{2m}
    = \\\frac{\pi^{\frac{d-1}{2}}\Gamma(a_{\mathcal{O,\phi}}+1)}{\Gamma\left(a_{\mathcal{O},\phi}+m+\frac{d+1}{2}\right)4^mm!}\left(\Delta^{m}K\right)(\rmi,\underline{0})
\end{multline}
since $\Delta^m Q_{2m}(\underline{0})=\left(\Delta^{m}K_{}\right)(\rmi,\underline{0})$.

\section{Details on large frequency expansion}\label{app:WKB_analysis}
In this Appendix, we discuss how to obtain the large-$\w_E$ expansion of the holographic retarded correlator $\widetilde{G}_R(\rmi\w_E)$ defined in equation \eqref{eq:retcolholo}. We follow the WKB arguments of \cite{Afkhami-Jeddi:2025wra,Grassi:2026ekz} but focus on the shear component of the stress tensor. 

The scalar equation \eqref{eq:scalar_eqn} can be brought to normal form by setting 
\begin{equation}
    Z(u) =\frac{ u^{(d-1)/2}}{\sqrt{1-u^{d}}} \psi(u).
\end{equation}
The equation can then be written as 
\begin{equation}\label{eq:normal}
    \psi''(u)-\left[\w^2 V_0(u)+V_2(u)\right]\psi(u)=0,
\end{equation}
with 
\begin{equation}
\begin{aligned}
     V_0(u) &=-\frac{1  }{(1-u^{d})^2},\\
        V_2(u) &= \frac{-u^{2d}-2(d^2-1)u^{d}+d^2-1}{4u^2(1-u^{d})^2}.
\end{aligned}
\end{equation}
 The large-$\w$ expansion of $G_R(\w)$ can be deduced by solving the equation \eqref{eq:normal} for large-$\w$. The natural way to do this is via a WKB expansion. One defines
\begin{equation}
    \psi(u) = \exp\left(\int S(u')\, du'\right)
\end{equation}
 where $S$ obeys the Riccati equation 
 \begin{equation}\label{eq:Riccati}
     S' +S^2-\w^2V_0(u) -V_2(u)=0.
 \end{equation}
 One then solves for $S$ by expanding for large-$\w$
 \begin{equation}
     S=\sum_{n=-1}^\infty\w^{-n}S_n(u).
 \end{equation}
 At leading order, we have 
 \begin{equation} \label{eq:Sminus1}
     S_{-1}(u) =\pm \sqrt{V_0(u)}
 \end{equation}
 and one defines $S_+$ and $S_-$ as the solutions to the recurrence relation taking the $+$ or $-$ sign in \eqref{eq:Sminus1} respectively.
 
 Finally, we can define 
 \begin{equation}
     S_\text{odd} = \frac{1}{2}(S_+ -S_-),
 \end{equation}
and by using the Riccati equation, one can show that the WKB basis of solutions is given by 
\begin{equation}
    \psi_\pm(u) = \frac{1}{\sqrt{S_\text{odd}}}\exp\left(\pm \int^u S_\text{odd}(u') \, du'\right)
\end{equation}
 The first few non-zero terms of the large-$\w$ series of $S_\text{odd}$ are

\begin{equation}\label{eq:sodd_expansion}
\begin{aligned}
  S_{\text{odd},-1}(u) &=\frac{\rmi}{1-u^{d}},\\
  S_{\text{odd},1}(u)  &=-\frac{\rmi (d-1)}{8u^2}\big[d+1+(d-1)\,u^{d}\big],\\
 S_{\text{odd},3}(u) &=\frac{\rmi (d-1)}{128u^4}\Big[(25-d^2)(d+1)\\
  &\quad+(25-d^2)(d-3)\,u^{d}\\
  &\quad-(3d-5)(5d^2-16d+15)\,u^{2d}\\
  &\quad+25(d-1)^3\,u^{3d}\Big].
\end{aligned}
\end{equation}
 
 By expanding $\psi_\pm(u)$ close to $u=1$, it is clear that the infalling solution is given by $\psi_+(u)$. For purely positive imaginary $\w$, this solution can be analytically continued from the horizon to the boundary of AdS. Typically, these analytic continuations are subject to discontinuous jumps known as Stokes jumps. However, if $\w$ is positive imaginary then the infalling solution is always exponentially suppressed along the physical interval $u \in (0,1)$, thus it does not have any Stokes jumps as it is analytically continued from $u=1$ to $u=0$. See \cite{Aniceto:2026vtv} for a more detailed discussion.
 
 The next step is to find the small-$u$ expansion of $\psi_+(u)$. For $u$ sufficiently close to $0$, we have $S_{\text{odd},n} \sim u^{-n-1}$. This implies that as $\psi_+(u)$ is analytically continued to $u=0$ we eventually have $\w^{n+1}u^{-n-1}\sim1$ and the WKB expansion can no longer be trusted as each term is $\mathcal{O}(1)$. 

 To solve this issue, we introduce a rescaled coordinate in the original equation \eqref{eq:normal}
 \begin{equation}
     x = -\rmi \w u
 \end{equation}
so that large-$x$ corresponds to the WKB solutions and small-$x$ corresponds to the Frobenius expansion around $u=0$.
We then construct solutions in terms of $x$ by requiring that the large-$x$ behaviour of our solutions matches to $\psi_+(u)$. The rescaled equation is given by 
\begin{equation}\label{eq:inner}
    \psi''(x)-\sum_{n=0}^\infty(-\rmi\w)^{-dn}\mathcal{V}_n(x)\psi(x)=0
\end{equation}
where 
\begin{equation}
\begin{aligned}
      \mathcal{V}_0(x) &= 1 + \frac{(d^2-1)}{4x^2}\\
         \mathcal{V}_n(x) &= (n+1)x^{dn}-\frac{d^2}{4}(n-1)x^{dn-2}, \, n\geq 1.
\end{aligned}
\end{equation}
We solve equation \eqref{eq:inner} as a large-$\w$ expansion:
\begin{equation}\label{eq:psi_sum}
    \psi(x) =\sum_{n=0}^\infty (-\rmi \w)^{-dn}\psi_n(x),
\end{equation}
and the components $\psi_n(x)$ obey 
\begin{equation}
    \psi''_n(x) -\mathcal{V}_0(x) \psi_n(x) = \sum_{k=1}^{n}\mathcal{V}_k(x)\psi_{n-k}(x).
\end{equation}
The leading order solution that matches to $\psi_+(u)$ for large-$x$ is 
\begin{equation}
    \psi_0(x) = \sqrt{x}K_{d/{2}}(x)
\end{equation}
To calculate the solutions $\psi_n$, we adapt the methods of \cite{Afkhami-Jeddi:2025wra} Appendix A to our case. If we define 
\begin{equation}
    f_\nu(x) = \sqrt{x}K_{\nu}(x)
\end{equation}
and 
\begin{equation}
    D_\nu f_\mu \equiv f''_\mu(x)-\left(1+\frac{\nu^2-1/4} {x^2}\right)f_\mu (x)
\end{equation}
Then we have 
\begin{equation}
\begin{aligned}
  D_\nu^{-1}\big[x^n f_\nu\big]
  &=-\frac{x^{n+1}f_{\nu+1}}{2(n+1)}
  +\frac{n(n-2\nu)}{2(n+1)}\,D_\nu^{-1}\big[x^{n-1}f_{\nu+1}\big],\\[4pt]
  D_\nu^{-1}\big[x^n f_{\nu+1}\big]
  &=-\frac{x^{n+1}f_{\nu}}{2(n+1)}
  +\frac{n+1+2\nu}{2}\,D_\nu^{-1}\big[x^{n-1}f_{\nu}\big].
\end{aligned}
\end{equation}

The functions $\psi_n(x)$ can then be calculated by applying these relations recursively to \eqref{eq:inner}. The recursion terminates when either $n=0$ or $n =2\nu =d$. When $d$ is even, the recursion is applied to terms of the form $x^{2m}f_\nu$ and $x^{2m+1}f_{\nu+1}$ with $m\in\mathbb{Z}_{\geq0}$. This means that the recursion always reaches the $n=0$ case and terminates. For $d$ odd the recursions are applied to $x^{2m+1}f_\nu$ and $x^{2m+2}f_{\nu+1}$ but with $m\geq (d-1)/2$ so the recursion always reaches $n=d$ and terminates. The resulting form of $\psi_n(x)$ is given by
\begin{equation}
    \psi_n(x) = P_n(x)\sqrt{x}K_{d/2}(x) + Q_n(x)\sqrt{x}K_{1+d/2}(x) \
\end{equation}
where $Q_n(x)$ and $P_n(x)$ are polynomials determined by the recursion. The large-$\w_E$ expansion of the retarded Green's function can then be extracted by taking the ratio of the coefficients of the constant term and the $x^d$ term appearing in the sum given by equation \eqref{eq:psi_sum}.

\end{document}